\documentclass[11pt]{article}
\usepackage{amsmath, amsthm, amssymb, mathtools,comment}
\usepackage[dvipsnames]{xcolor}
\usepackage[T1]{fontenc}
\usepackage{lmodern,microtype}
\usepackage[colorlinks=true,citecolor=blue,linkcolor=blue]{hyperref}
\hypersetup{
    colorlinks,
    linkcolor={red!50!black},
    citecolor={blue!50!black},
    urlcolor={blue!80!black}
}

\usepackage[margin=1in,letterpaper]{geometry}
\usepackage[capitalize,noabbrev,nameinlink]{cleveref}
\newtheorem{theorem}{Theorem}[section]
\newtheorem{lemma}[theorem]{Lemma}

\newtheorem{conjecture}[theorem]{Conjecture}
\newtheorem{proposition}[theorem]{Proposition}
\newtheorem{corollary}[theorem]{Corollary}
\theoremstyle{definition}

\theoremstyle{remark}
\newtheorem{remark}[theorem]{Remark}
\theoremstyle{plain}
\crefname{claim}{Claim}{Claims}
\crefname{conjecture}{Conjecture}{Conjectures}
\crefname{observation}{Observation}{Observations}
\crefname{remark}{Remark}{Remarks}
\crefname{lemma}{Lemma}{Lemmas}
\crefname{proposition}{Proposition}{Propositions}
\crefname{corollary}{Corollary}{Corollaries}
\crefname{definition}{Definition}{Definitions}
\newcommand{\deffont}[1]{\textnormal{\textsf{#1}}} 
\newcommand{\cC}{\ensuremath{\mathcal{C}}} 
\newcommand{\F}{{\mathbb F}}
\newcommand{\PR}[1]{\mathrm{Pr}\left[ #1\right]}
\newcommand{\E}[1]{\mathbb{E}\left[ #1\right]}

\newcommand{\Var}[1]{\mathrm{Var}\left( #1\right)}
\newcommand{\inparen}[1]{\left(#1\right)}
\newcommand{\supp}{\operatorname{supp}}

\newcommand{\LD}[2]{\ensuremath{\inparen{#1,#2}\text{-list-decodable}}}
\newcommand{\eps}{\varepsilon}
\newcommand{\wt}[1]{\mathrm{wt}\left(#1\right)}
\newcommand{\ceil}[1]{\left\lceil#1\right\rceil}
\newcommand{\floor}[1]{\left\lfloor#1\right\rfloor}
\let\svthefootnote\thefootnote
\newcommand\blfootnote[1]{%
	\renewcommand{\thefootnote}{}%
	\begin{NoHyper}\footnotetext{#1}\end{NoHyper}%
	\let\thefootnote\svthefootnote%
}
\usepackage{booktabs}
\hypersetup{pdftitle={Random Linear Codes do not Satisfy the List Decoding Elias Bound},
  pdfauthor={Yuval Epelbaum, Tal Leonov, Jonathan Mosheiff}}

\renewenvironment{quote}
  {\list{}{\leftmargin=10.8em\rightmargin=\leftmargin}\item\relax\centering}
  {\endlist}

\title{\vspace{-1.35em}Random Linear Codes do not Satisfy the List Decoding Elias Bound}
\author{Yuval Epelbaum$^*$ \qquad Tal Leonov$^*$ \qquad Jonathan Mosheiff$^*$}
\date{}

\begin{document}
\maketitle
\vspace{-1.25em}
\blfootnote{$^*$Stein Faculty of Computer and Information Science, Ben-Gurion University.\\
\texttt{yuvalepe@post.bgu.ac.il, leonovt@post.bgu.ac.il, mosheiff@bgu.ac.il}.}

\begin{abstract}
\setlength{\parskip}{.35em}
For a uniformly random code, a rate gap of $1/L$ from list-decoding capacity suffices to keep the list size at most $L$. This bound, due to Elias, holds for every alphabet size and decoding radius. Does the same hold, up to an absolute constant, for random linear codes?

We show that it does not, disproving a longstanding conjecture. For example, when $q$ is of order $L^{3/4}$ and the decoding radius is $1-L^{-1/2}$, random linear codes require a rate gap of $\Omega(L^{-3/4})$. This exceeds the Elias bound by a factor of $\Omega(L^{1/4})$.

For $q=\Theta(\sqrt L)$ and decoding radii $\rho$ satisfying $1-1/q-\rho=\Theta(1/q)$, we obtain a lower bound of $\Omega(1/(\sqrt L\ln L))$. At this alphabet size, the upper bound of Yuan and Zhu has the same order and holds for every radius. In particular, no bound of the form $O(L^{-a})$ with $a>1/2$ holds uniformly.

Our bad lists consist of zero and all the nonzero multiples of about $L/q$ linearly independent codewords, lying in a single Hamming ball around a carefully chosen center.
\end{abstract}

\section{Introduction}
\label{sec:intro}

A code $\cC\subseteq\F_q^n$ is \deffont{$(\rho,L)$-list-decodable} if every Hamming ball of radius $\rho n$ contains at most $L$ codewords. In other words, if we receive a word $z$ and know that at most $\rho n$ symbols were corrupted, then there are at most $L$ candidates for the transmitted codeword.

List decoding, introduced by Elias~\cite{Eli57} and Wozencraft~\cite{Woz58}, relaxes unique decoding (the case $L=1$). By allowing the decoder to output a short list of candidates, one can correct more errors at the same rate.

\paragraph{Capacity and the rate gap.}
Fix a prime power $q$ and a radius $\rho\in(0,1-1/q)$. Write $B_\rho(z)$ for the Hamming ball of radius $\rho n$ around $z$ and let
\[
  h_q(x)=x\log_q\frac{q-1}{x}+(1-x)\log_q\frac{1}{1-x}
\]
be the $q$-ary entropy function, so that $|B_\rho(z)|=q^{h_q(\rho)n-o(n)}$.

A code of rate $R$ has $q^{Rn}$ codewords, and each codeword belongs to $|B_\rho(0)|$ balls. Dividing by the number $q^n$ of centers, we find that the average list size is $q^{(R-1+h_q(\rho))n-o(n)}$. Thus above rate $1-h_q(\rho)$ even the average list size is exponential in $n$, while below it bounded list sizes are achievable (Section~\ref{sec:conjecture}).

We call $1-h_q(\rho)$ the \deffont{list-decoding capacity}~\cite{Elias91,Gur06} and $\eps=1-h_q(\rho)-R$ the \deffont{rate gap}. We study the following question.
\begin{quote}\em
    How large must the rate gap be for list size $L$, 
    and how does the answer depend on $q$ and $\rho$?
\end{quote}

This question has been studied extensively for random linear codes. Under suitable hypotheses, list-decoding guarantees for random linear codes transfer to random LDPC codes~\cite{MRRSW20}, random Reed--Solomon codes~\cite{LMS25} and randomly punctured low-bias codes~\cite{GM24}. List decoding is also closely related to maximum load in linear hashing~\cite{ADMPT99,JKZ25,KM26}. The general transfer theorem of~\cite{KLMS26} applies to both problems.

\subsection{The \texorpdfstring{$1/L$}{1/L} Benchmark and the Uniform Conjecture}
\label{sec:conjecture}

\paragraph{Plain random codes.}
For uniformly random codes a gap of $1/L$ suffices, independently of $q$ and $\rho$.
We recall Elias's proof~\cite{Elias91,GHK11}. Choose a uniformly random subset of $\F_q^n$ of size $q^{Rn}$, where $R=1-h_q(\rho)-\eps$. Each fixed set of $L+1$ distinct words is contained in the code with probability at most $(q^{Rn}/q^n)^{L+1}$. Thus the expected number of choices of a center and $L+1$ distinct codewords in its ball is at most
\[
 q^n\left(|B_\rho(0)|\,q^{-(1-R)n}\right)^{L+1}
 \le q^n q^{-\eps n(L+1)}.
\]
For $\eps=1/L$ this bound is $q^{-n/L}$, so with high probability the code is $\LD{\rho}{L}$.
We refer to a guarantee of the form $\eps=O(1/L)$ with an absolute constant as the \deffont{Elias bound}.

For every fixed $q$ and $\rho$, Rudra showed that this is tight up to a constant for uniformly random codes~\cite{Rud11}. At rate $1-h_q(\rho)-\eps$, such a code typically requires list size at least $c_{q,\rho}/\eps$.
Whether \emph{every} code requires gap $\Omega(1/L)$ remains open~\cite{GV10}. Known lower bounds for arbitrary codes are much weaker~\cite{Bli86,GN14}.

\paragraph{Random linear codes: a long line of work.}
A random linear code of rate $R=k/n$ is a uniformly random $k$-dimensional subspace of $\F_q^n$. The probability that the code contains $L+1$ given words depends only on the dimension of their span. When the words are linearly dependent, this probability can be much larger than in the argument for plain random codes.
The question of whether linearity increases the required list size goes back to Elias, who described it as the most obvious problem left open by the random-coding results~\cite{Elias91} (see~\cite{GHK11}).

The classical argument of Zyablov and Pinsker gives only list size $q^{O(1/\eps)}$~\cite{ZP81}, exponentially worse than for random codes.
Guruswami, H\aa stad and Kopparty removed this loss for fixed parameters, obtaining list size $C_{q,\rho}/\eps$ for every fixed $q$ and $\rho$ by bounding how many points of a Hamming ball can lie in the span of a few random points of that ball~\cite{GHK11}. Their constant degrades as $\rho\to1-1/q$.

Building on~\cite{GHSZ02}, Li and Wootters~\cite{LW18} improved the binary bound to $h_2(\rho)/\eps+2$ for every admissible $\rho$ and $\eps$. This bound was later extended to average-radius list decoding~\cite{GLMRSW20}.

For ordinary list decoding, Yuan and Zhu~\cite{YZ26} and Silas~\cite{Sil26} recently showed that the analogous leading term $h_q(\rho)/\eps$ is optimal for every fixed $q$ and $\rho$, matching the lower bound of~\cite{GLMRSW20}. Yuan and Zhu obtained list size $h_q(\rho)/\eps+O_{q,\rho}(1)$. Silas showed that for sufficiently small $\eps$ the list size is either $\lfloor h_q(\rho)/\eps\rfloor$ or $\lfloor h_q(\rho)/\eps\rfloor+1$ with high probability.

\paragraph{The uniform conjecture.}
Throughout, \emph{with high probability} means with probability tending to one as the block length $n$ tends to infinity, with $L$, $q$ and $\rho$ fixed. We then let $L$ grow, allowing $q$ and $\rho$ to vary with $L$. A uniform bound uses the same constant for all $q$, $\rho$ and $L$, although the block length at which it takes effect may depend on all three.

Since $h_q(\rho)\le1$, the bounds of Yuan and Zhu and of Silas imply that a gap of $2/L$ suffices for all $L\ge L_0$, where $L_0$ may depend on $q$ and $\rho$.

For $q=2$, substituting $\eps=2/L$ in the bound of Li and Wootters gives $h_2(\rho)L/2+2\le L$ whenever $L\ge4$ and the rate is positive. For larger alphabets, the additive term of Yuan and Zhu depends on $q$ and $\rho$, as does the upper bound on $\eps$ in the theorem of Silas.

For arbitrary $q$, $\rho$ and $L$, Kumar and Mon~\cite{KM26} showed that a gap of $O(q/L)$ suffices. A separate result of Yuan and Zhu~\cite[Theorem~1.5]{YZ26} gives $O(q/(L\ln q))$ even for the stronger notion of average-radius list decoding (see Section~\ref{sec:related-works}).
The bound for plain random codes suggests that the dependence on $q$ can be removed.

\begin{center}
\fbox{\begin{minipage}{0.94\textwidth}
\begin{conjecture}[Uniform Elias Conjecture]
\label[conjecture]{conj:uniform}
  There is an absolute constant $C$ such that for every prime power $q$,
  every $\rho\in(0,1-1/q)$, every $L\geq1$, and every $\eps\in[C/L,\,1-h_q(\rho))$,
  a uniformly random linear code of rate $1-h_q(\rho)-\eps$ is
  $(\rho,L)$-list-decodable with probability $1-o_n(1)$.
  Equivalently, list size $C/\eps$ suffices for every $q$, $\rho$ and $\eps$.
\end{conjecture}
\end{minipage}}
\end{center}

Kumar and Mon recently called this uniform bound ``the dream''~\cite{KM26}, and Guruswami, Li and Singhal call it ``an outstanding question''~\cite{GLS26}.
It differs from the conjecture of~\cite{GLMRSW20}, which fixes $q$ and $\rho$ and asks for the sharp constant as $\eps\to0$.

\subsection{Our Result}
\label{sec:our-contributions}

We show that Conjecture~\ref{conj:uniform} is false.

For a concrete example, take a large prime power $m$ and set
\[
  L=m^4,\qquad q=m^3,\qquad \rho=1-\frac{1}{m^2}.
\]
For a uniformly random code it suffices to take a gap of $1/m^4$. We show that a random linear code needs a gap of at least $c/m^3$ for an absolute constant $c>0$. Thus the ratio between the two gaps grows at least linearly in $m$.

We obtain a lower bound of order $1/q$ for the following range of parameters.

\begin{theorem}[Informal version of Theorem~\ref{thm:main}]
\label{thm:informal-general}
  Fix $\tfrac12<\alpha<1$ and $1-\alpha\le\beta<\alpha$. Suppose that
  \[
    q=\Theta(L^\alpha)\qquad\text{and}\qquad 1-\rho=\Theta(L^{-\beta}).
  \]
  Then a random linear code needs a rate gap of $\Omega(1/q)=\Omega(L^{-\alpha})$ to be $\LD{\rho}{L}$ with high probability.
\end{theorem}

Hence no bound of the form $O(L^{-a})$ with $a>1/2$ holds uniformly in $q$ and $\rho$. Indeed, given such an $a$, take $\alpha$ strictly between $1/2$ and $\min\{a,1\}$.

The same construction also applies at the endpoint $\alpha=1/2$. For $q=\Theta(\sqrt L)$ and $1-1/q-\rho=\Theta(1/q)$, we obtain a lower bound of $\Omega(1/(\sqrt L\ln L))$ (\Cref{cor:root}). This includes $\rho=1-\kappa/q$ for every fixed $\kappa>1$. At this alphabet size the upper bound of Yuan and Zhu~\cite{YZ26} has the same order and holds for every radius. Table~\ref{tab:results} summarizes the bounds.

The $O(q/(L\ln q))$ bound of Yuan and Zhu gives a sufficient gap of $O(1/\sqrt L)$ whenever $q=O(\sqrt L\ln L)$. The following question remains open.
\begin{center}
  \emph{Does a gap of $O(1/\sqrt L)$ suffice uniformly in $q$ and $\rho$?}
\end{center}

\begin{table}[!ht]
\centering
\small
\setlength{\tabcolsep}{4pt}
\renewcommand{\arraystretch}{1.2}
\begin{tabular*}{\linewidth}{@{\extracolsep{\fill}}llll@{}}
\toprule
Parameters & Rate gap & For $q=\Theta(L^{\alpha})$ & Reference \\
\midrule
Plain random codes & $O(1/L)$ & $O(1/L)$ & \cite{Elias91,GHK11} \\
\midrule
\multicolumn{4}{@{}l}{\emph{Random linear codes: upper bounds}} \\
Fixed $q,\rho$ & $(h_q(\rho)+o(1))/L$ (tight) & --- & \cite{GLMRSW20,YZ26,Sil26} \\
$q=2$, $L>2$ & $\le h_2(\rho)/(L-2)$ & --- & \cite{LW18} \\
Any $q,\rho$ & $O(q/L)$ & $O(L^{\alpha-1})$ & \cite{KM26} \\
Any $q,\rho$ & $O(q/(L\ln q))$ & $O(L^{\alpha-1}/\ln L)$ & \cite{YZ26} \\
\midrule
\multicolumn{4}{@{}l}{\emph{Random linear codes: lower bounds}} \\
$1-\rho=\Theta(L^{-\beta})$ & $\Omega(1/q)$ & $\Omega(L^{-\alpha})$ & \Cref{thm:main} \\
$1-1/q-\rho=\Theta(1/q)$, $\alpha=\tfrac12$ & $\Omega(1/(q\ln q))$ & $\Omega(1/(\sqrt L\ln L))$ & \Cref{cor:root} \\
\bottomrule
\end{tabular*}
\caption{Rate gap for $(\rho,L)$-list decodability. Upper bounds give sufficient gaps and lower bounds give necessary gaps. The third column assumes fixed $\alpha>0$. Both lower bounds require $q=\Theta(L^\alpha)$, with $\tfrac12<\alpha<1$ and $1-\alpha\le\beta<\alpha$ for the first.}
\label{tab:results}
\end{table}

\paragraph{Why linearity hurts.}
Let $a_1,\ldots,a_t$ be linearly independent words in a linear code, where $t=\ceil{L/(q-1)}$. The code also contains all their nonzero multiples. We call each set $A_i=\{\lambda a_i:\lambda\in\F_q^*\}$ an \emph{arm}. By linear independence the arms are pairwise disjoint, so
\[
  S=\{0\}\cup A_1\cup\cdots\cup A_t
  \qquad\text{satisfies}\qquad |S|=1+t(q-1)>L.
\]
We call a set of more than $L$ codewords in a common ball of radius $\rho n$ a \emph{bad list}. A bad list of the form $S$ is a \emph{centered star}.

If each $a_i$ had weight at most $\rho n$, we would have $S\subseteq B_\rho(0)$. But at any fixed gap $\eps>0$, the expected number of nonzero codewords in $B_\rho(0)$ is at most $q^{-\eps n}$.

Instead we take codewords of weight slightly \emph{larger} than $\rho n$. At a coordinate where all $a_i$ are nonzero, the $q-1$ words on each arm take every nonzero value exactly once. Changing the center symbol from zero to any nonzero value therefore gains one agreement on every arm and loses none on the arms.

If the $t$ supports have $\Theta(n)$ coordinates in common, we can change the center on $\Theta(n)$ of them while keeping zero in the ball. Distributing the gains nearly evenly among the $q-1$ points of each arm gives each point $\Theta(n/q)$ new agreements. This lets us start with codewords of weight $\rho n+\Theta(n/q)$.

Allowing this extra weight lets us find the codewords at a lower rate. For $\rho<w<1$, there are $q^{n(h_q(w)+o_n(1))}$ words of weight $\ceil{wn}$. A fixed nonzero word lies in the code with probability $(q^k-1)/(q^n-1)$, so the expected number of codewords of this weight is
\[
  q^{n(h_q(w)-h_q(\rho)-\eps+o_n(1))}.
\]
When $h_q(w)-h_q(\rho)>\eps$, the expectation tends to infinity. We show in \Cref{lem:shell} that for every fixed $M$, the code then contains at least $M$ such words with high probability.

The two restrictions on $\beta$ in \Cref{thm:informal-general} play different roles. In Section~\ref{sec:overview} we choose arms whose supports have at least $\rho^t n$ coordinates in common. When $\beta\ge1-\alpha$, we have $t(1-\rho)=O(1)$, so $\rho^t$ stays bounded away from zero.

When $\beta<\alpha$, we have $q(1-\rho)\to\infty$ and $h_q'(\rho)\to(\alpha-\beta)/\alpha>0$. Increasing the relative weight by $\Theta(1/q)$ then yields an entropy gain of $\Theta(1/q)$ (see Section~\ref{sec:proof}). Both conditions can hold precisely when $\alpha>1/2$.

\subsection{Additional Related Work}
\label{sec:related-works}

\paragraph{Average-radius list decoding.}
Average-radius list decodability requires that every $L+1$ distinct codewords have \emph{average} distance greater than $\rho n$ from every center.
For this stronger notion, Guruswami, Li and Singhal proved list size $O_{q,\rho}(1/\eps)$ over every fixed field and asked whether the constant can be made absolute~\cite{GLS26}.
Yuan and Zhu answered this negatively~\cite{YZ26}. In particular, for $\rho=1-\kappa/q$ with fixed $\kappa>1$, the leading constant grows like $q/\log q$.

The construction of Yuan and Zhu~\cite{YZ26} combines a star with \emph{singletons}, points taken without their multiples. The singletons lie slightly outside the ball, but the star brings the average distance down to at most $\rho n$. This suffices to violate average-radius list decodability. To violate ordinary list decodability we need more than $L$ points \emph{inside} the ball. In our construction every point of the star lies inside it.

\paragraph{List recovery.}
In zero-error list recovery, each coordinate specifies $\ell$ possible symbols and we must list all codewords consistent with them. Here the cost of linearity can be exponential. For $q=\ell^s$ with $\ell$ a prime power and $s\ge2$, at rate $1-\log_q\ell-\eps$ an output list size of $O(\ell/\eps)$ suffices for uniformly random codes, whereas random linear codes need $\ell^{\Omega(1/\eps)}$~\cite{GLMRSW20}. For bounds near the generalized Singleton bound see~\cite{RY24,LS25}.
For fixed $q,\ell$ and a fixed positive error fraction $\rho<1-\ell/q$, on the other hand, random linear codes achieve output list size $O_{\rho,\ell,q}(1/\eps)$ at gap $\eps$ from list-recovery capacity~\cite{DMRR25}.
Our result shows that a polynomial cost of linearity appears already for list decoding in the parameter range of \Cref{thm:informal-general}.

\paragraph{Very large alphabets.}
When $q$ is exponentially large, the natural benchmark is the generalized Singleton bound. Both random linear codes and random Reed--Solomon codes approach it~\cite{AGL24,LMS25,GG26}.
These guarantees require $q$ exponential in the inverse gap, whereas our alphabets are polynomial in $L$ and our benchmark is $1-h_q(\rho)$.

\section{Main Result}
\label{sec:results}

\begin{theorem}[Main]
\label{thm:main}
  Fix $\tfrac12<\alpha<1$ and $1-\alpha\le\beta<\alpha$. Let $q=q(L)$ be a prime power and let $\rho=\rho(L)\in(0,1-1/q)$ satisfy
  \[
    q=\Theta(L^\alpha)\qquad\text{and}\qquad 1-\rho=\Theta(L^{-\beta}).
  \]
  Set
  \[
    t=\ceil{\frac{L}{q-1}}
    \qquad\text{and}\qquad
    \Delta=\frac{\alpha-\beta}{2\alpha}\cdot\frac{\rho^t}{q}.
  \]
  Then $\rho^t=\Omega(1)$ as $L\to\infty$, so $\Delta=\Theta(1/q)$.

  Let $\cC$ be a random linear code of rate $R=k/n$, chosen uniformly among the $k$-dimensional subspaces of $\F_q^n$. For all sufficiently large $L$ and all sufficiently large $n$ depending on $L$, if $1-h_q(\rho)-R\le\Delta$, then
  \[
    \PR{\cC\text{ is }\LD{\rho}{L}}\le q^{-\Delta n/2}.
  \]
\end{theorem}

We prove \Cref{thm:main} in two steps. In Section~\ref{sec:overview} we give conditions on $w$ and $R$ under which a random linear code of rate $R$ contains, with high probability, a centered star generated by codewords of relative weight $w$. In Section~\ref{sec:proof} we choose $w$ and derive the claimed rate gap.

\begin{remark}[A concrete instance]
\label[remark]{rem:example}
  In the example of Section~\ref{sec:our-contributions}, $L=m^4$, $q=m^3$ and $\rho=1-1/m^2$. Since $m$ arms together with zero give only $m^4-m+1$ points, we need $m+1$ arms.

  Suppose that $a_1,\ldots,a_{m+1}$ are linearly independent codewords, each of weight greater than $\rho n$. Write $\supp(a)=\{j\in[n]:a_j\ne0\}$. Since each $a_i$ has fewer than $n/m^2$ zeros, the union bound gives
  \[
       \frac1n\left|\bigcap_{i=1}^{m+1}\supp(a_i)\right|
       \ge 1-\frac{m+1}{m^2}.
  \]
  Thus for \emph{every} such choice of codewords, we can change the center symbol on almost all coordinates without losing an agreement on any arm.
\end{remark}

\section{Building a Centered Star}
\label{sec:overview}

Consider again $L=m^4$ and $q=m^3$, but now take $\rho=1-1/m$. We still need $t=m+1$ arms. For any $m+1$ codewords $a_1,\ldots,a_{m+1}$ of weight greater than $\rho n$, the union bound of \Cref{rem:example} gives
\[
   \frac1n\left|\bigcap_{i=1}^{m+1}\supp(a_i)\right|
   \ge 1-\frac{m+1}{m}=-\frac1m,
\]
which is vacuous. However, from any sufficiently large set of codewords of a fixed relative weight $w>\rho$, we can \emph{choose} $m+1$ linearly independent words satisfying
\[
   \frac1n\left|\bigcap_{i=1}^{m+1}\supp(a_i)\right|
   \ge \rho^{m+1}=(1-1/m)^{m+1}\longrightarrow 1/e.
\]

For general $q,L$ and $\rho$, let $t=\ceil{L/(q-1)}$. Suppose we have a large set of codewords of relative weight $w>\rho$, ignoring rounding for now. If the $t$ supports were independent uniform subsets of $[n]$ of size $wn$, each coordinate would belong to their intersection with probability $w^t$. The expected size of the intersection would therefore be $w^t n$.
\Cref{lem:common} shows that for any $0<s<w^t$, we can choose $t$ linearly independent words $a_1,\ldots,a_t$ whose supports have at least $sn$ coordinates in common, provided our set is sufficiently large. In particular, we can take $s=\rho^t$, as in the example above.

To construct the center $c$, take a set $J$ of $sn$ coordinates in the common support. Choose $c_j$ independently and uniformly from $\F_q^*$ for $j\in J$ and put $c_j=0$ elsewhere. Since $d(0,c)=sn$, we need $s\le\rho$ to keep zero in the ball. For each $\lambda\in\F_q^*$ and $i\in[t]$, the word $\lambda a_i$ gains an agreement with probability $1/(q-1)$ at each coordinate in $J$. Thus
\[
   \frac1n\,\E{d(\lambda a_i,c)}=w-\frac{s}{q-1}.
\]
For $s>(q-1)(w-\rho)$ the expected relative distance is strictly less than $\rho$. By concentration of the number of agreements and a union bound over the $t(q-1)$ words, with high probability they all lie in $B_\rho(c)$.

It therefore suffices to choose $s$ such that
\[
   (q-1)(w-\rho)<s<\min\{\rho,w^t\}.
\]
Requiring this interval to be nonempty gives condition~\eqref{eq:criterion} in the following proposition. We prove the proposition in Section~\ref{sec:center}, using \Cref{lem:shell} to find sufficiently many words of weight $\ceil{wn}$ and \Cref{lem:common} to choose the arms.
\pagebreak[3]

\begin{proposition}
\label[proposition]{prop:star}
  Let $0<\rho<w\le 1-1/q$ and $t=\ceil{L/(q-1)}$. Suppose that
  \begin{equation}
    \label{eq:criterion}
    (q-1)(w-\rho)<\min\{\rho,w^t\}.
  \end{equation}
  Let $\cC$ be a uniformly random $k$-dimensional subspace of $\F_q^n$ of rate $R=k/n>1-h_q(w)$.
  With probability at least
  \[
    1-O_{q,L,\rho,w}\!\left(\sqrt n\,q^{-n(R-1+h_q(w))}\right),
  \]
  $\cC$ contains $t$ linearly independent codewords of weight $\ceil{wn}$ whose scalar multiples all lie in a single ball of radius $\rho n$. In particular, on this event $\cC$ is not $\LD{\rho}{L}$.
\end{proposition}

\subsection{Finding the Codewords}
\label{sec:shell}

We first bound the probability that the code contains fewer than $M$ words of weight $\ceil{wn}$, for any fixed $M$. This probability is exponentially small in $n$ whenever $R$ exceeds $1-h_q(w)$ by a fixed positive amount. This is the only step that uses the randomness of the code.

\begin{lemma}
\label[lemma]{lem:shell}
  Fix $0<w<1$ and a positive integer $M$. Let $\cC$ be a uniformly random $k$-dimensional subspace of $\F_q^n$ and put $R=k/n$. Then
  \[
    \PR{\cC\text{ contains fewer than }M\text{ words of weight }\ceil{wn}}
    \le O_{q,w,M}\!\left(\sqrt n\,q^{-n(R-1+h_q(w))}\right).
  \]
\end{lemma}
\begin{proof}
  Put $b=\ceil{wn}$. Since a word and its nonzero multiples enter the code together,
  we count lines, i.e., one-dimensional subspaces of $\F_q^n$.
  We say that a line has weight $b$ if its nonzero words have weight $b$.

  We may assume $k\ge1$, since the bound is trivial for $k=0$.
  There are $\binom nb(q-1)^{b-1}$ lines of weight $b$. By symmetry, the probability that
  $\cC$ contains a given line is $p=(q^k-1)/(q^n-1)$. Thus, by Stirling's formula, the number $N$ of such lines in $\cC$ has mean
  \[
    \mu=\E{N}=\binom nb(q-1)^{b-1}p
      =\Theta_{q,w}\!\left(\frac{q^{n(R-1+h_q(w))}}{\sqrt n}\right).
  \]
  Conditioning on the presence of one line can only decrease the probability that a second, distinct line lies in $\cC$.
  Indeed, all $q^n-q$ vectors outside the first line are equally likely to belong to $\cC$, and exactly $q^k-q$ of them do.
  The conditional probability is therefore
  \[
    \frac{q^k-q}{q^n-q}\le p.
  \]
  Thus the indicators for distinct lines have nonpositive covariance, so $\Var{N}\le\mu$.
  If $\mu\ge2M$, Chebyshev's inequality gives
  \[
    \PR{N<M}\le\PR{|N-\mu|\ge\mu/2}\le\frac{4}{\mu}.
  \]
  If $\mu<2M$, we use the trivial bound $\PR{N<M}\le1<2M/\mu$.
  In either case $\PR{N<M}=O_M(1/\mu)$. Each line contributes $q-1$ distinct words of weight $b$, so this proves the claim.
\end{proof}

\subsection{Choosing the Arms}
\label{sec:arms}

We now fix the code and sample $t$ words independently and uniformly from a set $D$ of codewords. For a given average weight, the expected size of the intersection of their supports is minimized when each coordinate occurs in equally many supports. We use this observation to find a tuple with a large common support, taking care that the words are also linearly independent.

\begin{lemma}[Common support]
\label[lemma]{lem:common}
  Fix $q,t$, $0<w<1$ and $0<s<w^t$. There is an $M=M(q,t,w,s)$ such that every set $D\subseteq\F_q^n$ of at least $M$ words of weight at least $wn$ contains linearly independent words $a_1,\ldots,a_t$ with
  \[
    \left|\bigcap_{i=1}^t\supp(a_i)\right|\ge sn.
  \]
\end{lemma}
\begin{proof}
  Take
  \[
    M>\frac{1+q+\cdots+q^{t-1}}{w^t-s}.
  \]
  Choose $a_1,\ldots,a_t$ independently and uniformly from $D$.
  For each $j\in[n]$, let $p_j$ be the fraction of words in $D$ that are nonzero at $j$.
  Averaging the relative weights of the words in $D$ gives $\frac1n\sum_j p_j\ge w$.
  Coordinate $j$ belongs to all $t$ supports with probability $p_j^t$.
  Thus, if $X$ denotes the fraction of coordinates in the intersection, Jensen's inequality gives
  \[
    \E{X}=\frac1n\sum_{j=1}^n p_j^t
    \ge\left(\frac1n\sum_{j=1}^n p_j\right)^t
    \ge w^t.
  \]
  The span of the first $i$ words contains at most $q^i$ words. Thus the probability that the tuple is linearly dependent is at most
  \[
    \frac{1+q+\cdots+q^{t-1}}{|D|}<w^t-s.
  \]
  If every linearly independent tuple had $X<s$, then, since $X\le1$, we would have
  \[
    \E{X}\le s+\PR{a_1,\ldots,a_t\text{ are linearly dependent}}<w^t,
  \]
  a contradiction.
\end{proof}

\subsection{Choosing the Center}
\label{sec:center}

\begin{proof}[Proof of \Cref{prop:star}]
  Choose $s$ with
  \[
    (q-1)(w-\rho)<s<\min\{\rho,w^t\}.
  \]
  Let $M=M(q,t,w,s)$ be the number of words required by \Cref{lem:common}.
  By \Cref{lem:shell}, except with probability $O_{q,L,\rho,w}(\sqrt n\,q^{-n(R-1+h_q(w))})$, the code contains at least $M$ words of weight $b=\ceil{wn}$.
  Fix any such code. By our choice of $M$, we can find $t$ linearly independent words $a_1,\ldots,a_t$ of weight $b$ whose supports have at least $sn$ coordinates in common. Let $J$ consist of $\floor{sn}$ of these coordinates.

  To distribute the $|J|$ new agreements nearly evenly on every arm, choose $c_j$ independently and uniformly from $\F_q^*$ for $j\in J$, and put $c_j=0$ elsewhere.

  Fix $i\in[t]$ and $\lambda\in\F_q^*$. Let $X_{i,\lambda}$ count the coordinates in $J$ on which $\lambda a_i$ agrees with $c$. At every coordinate in $J$, the word $\lambda a_i$ disagrees with zero and agrees with $c$ with probability $1/(q-1)$. Consequently,
  \[
    d(\lambda a_i,c)=b-X_{i,\lambda},
    \qquad X_{i,\lambda}\sim\operatorname{Bin}\left(|J|,\frac1{q-1}\right).
  \]
  By the law of large numbers, $d(\lambda a_i,c)/n$ converges in probability to
  $w-s/(q-1)<\rho$. Since $t(q-1)$ is fixed as $n\to\infty$, a union bound shows that for all sufficiently large $n$, the probability over $c$ that all these distances are at most $\rho n$ is positive. Thus for every such code there exists a single center that works for every point on every arm.

  Finally, $d(0,c)=|J|\le\rho n$. Linear independence makes the arms pairwise disjoint,
  so the ball contains $t(q-1)+1>L$ distinct codewords.
\end{proof}

\section{The Rate Gap}
\label{sec:proof}

Let $\eps=1-h_q(\rho)-R$. For a relative weight $w$ satisfying~\eqref{eq:criterion} and $\rho<w\le1-1/q$, the exponent in the probability bound of \Cref{prop:star} is determined by
\[
  R-1+h_q(w)=h_q(w)-h_q(\rho)-\eps.
\]
Thus the construction gives a bad list with high probability for every fixed gap $\eps<h_q(w)-h_q(\rho)$.

For any $w>\rho$ we can take $s=\rho^t$, since $s\le\rho$ and $s<w^t$. Choosing the center symbols uniformly in $\F_q^*$ on $sn$ coordinates common to all the supports gives each nonzero multiple $\rho^t n/(q-1)$ new agreements in expectation. We therefore take $w-\rho$ slightly smaller than $\rho^t/(q-1)$.

\begin{proof}[Proof of \Cref{thm:main}]
  Set
  \[
    w=\rho+\frac{\rho^t}{q}.
  \]
  Then $(q-1)(w-\rho)<\rho^t\le\min\{\rho,w^t\}$, which verifies~\eqref{eq:criterion}.
  It remains to check that $w\le1-1/q$ and to estimate $h_q(w)-h_q(\rho)$.

  Write $u=1-\rho=\Theta(L^{-\beta})$. First, since $\beta\ge1-\alpha$,
  \[
    tu=\ceil{\frac{L}{q-1}}u=\Theta(L^{1-\alpha-\beta})=O(1).
  \]
  As $u\to0$, this gives $\rho^t=(1-u)^t=\exp(-(1+o_L(1))tu)=\Omega(1)$.

  Next, $\beta<\alpha$ gives $qu\to\infty$.
  Thus $1/q=o_L(u)$, so $w<1-1/q$ for large $L$.
  For every $x$ between $\rho$ and $w$ we have $1-x=u+O(1/q)=(1+o_L(1))u$ and $x=1-o_L(1)$. Hence, uniformly on this interval,
  \[
    h_q'(x)=\log_q\frac{(q-1)(1-x)}{x}
    =1+\frac{\ln u}{\ln q}+o_L(1)
    =\frac{\alpha-\beta}{\alpha}+o_L(1).
  \]
  The mean value theorem now gives
  \begin{equation}
    \label{eq:gain}
    h_q(w)-h_q(\rho)
    =\frac{\rho^t}{q}\left(\frac{\alpha-\beta}{\alpha}+o_L(1)\right).
  \end{equation}
  By the definition of $\Delta$, the entropy gain in~\eqref{eq:gain} is $(2+o_L(1))\Delta$. Restricting the gap to at most $\Delta$ leaves room for the exponential probability bound in the theorem. Indeed, for all sufficiently large $L$, if $1-h_q(\rho)-R\le\Delta$, then
  \[
    R-1+h_q(w)
    \ge h_q(w)-h_q(\rho)-\Delta
    \ge \tfrac34\Delta.
  \]
  Applying \Cref{prop:star}, we obtain
  \[
    \PR{\cC\text{ is }\LD{\rho}{L}}
    \le O_{q,L,\rho,w}\!\left(\sqrt n\,q^{-3\Delta n/4}\right)
    \le q^{-\Delta n/2}
  \]
  for all sufficiently large $n$ depending on $L$. Since $\Delta=\Theta(1/q)$, this also proves \Cref{thm:informal-general}.
\end{proof}

\paragraph{Alphabets of size $\Theta(\sqrt L)$.}
At $\alpha=1/2$ no $\beta$ satisfies $1-\alpha\le\beta<\alpha$. For $1-1/q-\rho=\Theta(1/q)$ we still have $\rho^t=\Omega(1)$, but $w=\rho+\rho^t/q$ may exceed $1-1/q$. We therefore take $w$ at most halfway from $\rho$ to $1-1/q$. On $[\rho,w]$ the derivative of $h_q$ is now of order $1/\ln q$, which accounts for the logarithmic loss in the rate gap.

\begin{corollary}
\label[corollary]{cor:root}
  Suppose $q=\Theta(\sqrt L)$ and $1-1/q-\rho=\Theta(1/q)$. Then a random linear code needs a rate gap of
  \[
    \Omega\left(\frac{1}{q\ln q}\right)
     =\Omega\left(\frac{1}{\sqrt L\ln L}\right)
  \]
  to be $\LD{\rho}{L}$ with high probability.
\end{corollary}
\begin{proof}
  Write $\rho=1-\kappa/q$, where $\kappa=\kappa(L)$ satisfies $\kappa-1=\Theta(1)$. Since $t=\ceil{L/(q-1)}=\Theta(q)$, we have $\rho^t=(1-\kappa/q)^t=\Omega(1)$. Set
  \[
    \delta=\min\left\{\rho^t,\frac{\kappa-1}{2}\right\},
    \qquad w=\rho+\frac{\delta}{q}.
  \]
  Then $\delta=\Theta(1)$ and $(q-1)(w-\rho)<\delta\le\rho^t\le\min\{\rho,w^t\}$, as required by~\eqref{eq:criterion}. Moreover, $w\le1-(\kappa+1)/(2q)<1-1/q$. By concavity of $h_q$,
  \[
    h_q(w)-h_q(\rho)\ge \frac{\delta}{q}\,h_q'(w)
    =\frac{\delta}{q\ln q}\ln\frac{(q-1)(1-w)}{w}
    \ge\frac{\delta}{q\ln q}\ln\frac{\kappa+1}{2}.
  \]
  The last inequality uses $(q-1)/w\ge q$ and $q(1-w)\ge(\kappa+1)/2$. Since $\kappa-1=\Theta(1)$, the entropy gain is $\Omega(1/(q\ln q))$. For any gap $\eps\le\tfrac12(h_q(w)-h_q(\rho))$, we therefore have $R-1+h_q(w)=\Omega(1/(q\ln q))$. The result follows from \Cref{prop:star}.
\end{proof}

For $q=\Theta(\sqrt L)$, the lower bound of \Cref{cor:root} is tight up to a constant if we require a gap that suffices for every $\rho$. Indeed, Yuan and Zhu~\cite[Theorem~1.5]{YZ26} obtain a list size of at most
\[
  \floor{\frac{q-1}{q^{\eps/(h_q(\rho)+\eps)}-1}}+1.
\]
Since $h_q(\rho)+\eps\le1$, the denominator is at least $\eps\ln q$. At $\eps=q/(L\ln q)$ the fraction inside the floor is therefore at most $(q-1)L/q<L$. Thus a gap of $q/(L\ln q)$ suffices for every radius, and for $q=\Theta(\sqrt L)$ this is of order $1/(\sqrt L\ln L)$.

\paragraph{An upper bound for stars.}
Every centered star contains an entire line. More generally, suppose that a Hamming ball of radius $\rho n$ around $c$ contains an affine line $\{b+\lambda a:\lambda\in\F_q\}$ of codewords, where $a\ne0$. By linearity, $a$ is itself a codeword. At each coordinate in $\supp(a)$, exactly one of the $q$ points agrees with $c$. Averaging over the line gives
\[
  (1-1/q)\wt{a}
  \le \frac1q\sum_{\lambda\in\F_q}d(b+\lambda a,c)
  \le \rho n.
\]
Thus even a single such line requires a nonzero codeword of relative weight at most $w_*=\rho/(1-1/q)$.

Suppose first that $w_*\le1-1/q$. For a random linear code of rate $R=k/n$, the expected number of nonzero codewords of relative weight at most $w_*$ is at most
\[
  |B_{w_*}(0)|\,\frac{q^k-1}{q^n-1}
  \le q^{n(R-1+h_q(w_*))}.
\]
If $\eps>h_q(w_*)-h_q(\rho)$ is fixed, then $R-1+h_q(w_*)=h_q(w_*)-h_q(\rho)-\eps<0$. Hence with high probability no ball of radius $\rho n$ contains an affine line of codewords.

For a bad list containing a line to occur with high probability, we therefore need
\begin{equation}
  \label{eq:line}
  \eps\le h_q(v)-h_q(\rho),\qquad v=\min\{w_*,1-1/q\}.
\end{equation}
When $w_*>1-1/q$, the right-hand side of~\eqref{eq:line} is simply the capacity $1-h_q(\rho)$, so the inequality holds trivially.

In the range of \Cref{thm:main}, $w_*-\rho=\rho/(q-1)=o_L(1-\rho)$, so $v=w_*$ for large $L$. Throughout $[\rho,w_*]$ we still have $1-x=(1+o_L(1))(1-\rho)$, so the estimate $h_q'(x)=(\alpha-\beta)/\alpha+o_L(1)$ from the proof of \Cref{thm:main} holds on this larger interval. The mean value theorem gives
\[
  h_q(v)-h_q(\rho)=\frac1q\left(\frac{\alpha-\beta}{\alpha}+o_L(1)\right).
\]
Our construction takes $w=\rho+\rho^t/q$. By \Cref{prop:star} we can take any fixed gap strictly below the entropy gain $h_q(w)-h_q(\rho)$ in~\eqref{eq:gain}. For instance, we can take $\eps=(1-1/L)(h_q(w)-h_q(\rho))$ for each sufficiently large $L$ and then let $n$ tend to infinity.

When $\beta>1-\alpha$, we have $t(1-\rho)\to0$, so $\rho^t\to1$. The entropy gain in~\eqref{eq:gain} and the upper bound in~\eqref{eq:line} then agree to leading order. Thus our construction attains the best possible leading constant among stars.
At the endpoint $\beta=1-\alpha$, if $q\sim L^\alpha$ and $1-\rho\sim L^{-\beta}$, then $\rho^t\to1/e$, as in the example at the start of Section~\ref{sec:overview}. In this case the ratio of the upper bound in~\eqref{eq:line} to the entropy gain in~\eqref{eq:gain} tends to $e$.

\paragraph{A uniform bound for lists containing a line.}
For all $q$ and $\rho$, we have $(1-1/q)v\le\rho\le v$. By concavity of $h_q$ and $h_q(0)=0$,
\[
   h_q(\rho)\ge \frac{\rho}{v}h_q(v)\ge (1-1/q)h_q(v).
\]
Thus $h_q(v)-h_q(\rho)\le h_q(v)/q\le1/q$. For $q\ge\sqrt L$ and any fixed gap greater than $1/\sqrt L$, with high probability no ball of radius $\rho n$ contains a complete affine line of codewords. For $q\le\sqrt L$, the bound of Kumar and Mon~\cite{KM26} rules out \emph{every} bad list with high probability at a gap of $C_0q/L\le C_0/\sqrt L$ for an absolute constant $C_0$.

Taking $C>\max\{1,C_0\}$, we conclude that at gap $C/\sqrt L$, with high probability every ball of radius $\rho n$ containing a complete affine line of codewords contains at most $L$ codewords in total. Any construction forcing a gap of $\omega(1/\sqrt L)$ must therefore use bad lists containing no complete affine line.

Can lists containing no affine line force a rate gap of order $L^{-a}$ for some $a<1/2$?

\newpage
\section*{Acknowledgements}
The authors are supported by Israel Science Foundation grant \#3450/24.

\section*{AI Statement}
We used AI tools to simplify the proof and to help draft the manuscript. We take responsibility for all content.

\begingroup
\small
\newcommand{\etalchar}[1]{$^{#1}$}

\endgroup
\end{document}